\documentclass[10pt,aps,prd,twocolumn,superscriptaddress,longbibliography,nofootinbib,floatfix]{revtex4-1}

\usepackage[utf8]{inputenc}
\usepackage[english]{babel}
\usepackage{amsmath,amssymb,amsfonts,bm,cancel}
\usepackage{graphicx}
\usepackage[usenames,dvipsnames,svgnames,table]{xcolor}
\usepackage[colorlinks=True,linkcolor=blue,citecolor=blue,urlcolor=blue]{hyperref}
\usepackage[normalem]{ulem}
\usepackage[caption=false]{subfig}

\newcommand{\eff}{\mathrm{eff}}
\newcommand{\vac}{\mathrm{vac}}
\newcommand{\unruh}{\mathrm{Unruh}}
\newcommand{\MSbar}{\overline{\text{MS}}}

\begin{document}

\title{Chiral Symmetry Restoration in the Quark--Meson Model under Uniform Acceleration: From the Chiral Limit to the Physical Crossover}

\author{Jos\'{e} Victor Teixeira Magnus} \email{magnus.jose@acad.ufsm.br}
\affiliation{Departamento de F\'{i}sica, Universidade Federal de Santa Maria, 97105-900 Santa Maria, RS, Brazil}
\author{Moulindu Kundu} \email{moulindu.kundu10@e-uvt.ro}
\affiliation{Department of Physics, West University of Timișoara, Timișoara, 300223, Romania}

\author{Aritra Bandyopadhyay} \email{aritra.bandyopadhyay@bitmesra.ac.in}
\affiliation{Department of Physics, Birla Institute of Technology Mesra, Ranchi 835215, Jharkhand, India}
\author{Ricardo Luciano Sonego Farias} \email{ricardo.farias@ufsm.br}
\affiliation{Departamento de F\'{i}sica, Universidade Federal de Santa Maria, 97105-900 Santa Maria, RS, Brazil}
\affiliation{Center for Nuclear Research, Department of Physics, Kent State University, Kent, OH 44242 USA}

\author{Maxim Chernodub} \email{maxim.chernodub@cnrs.fr}
\affiliation{Institut Denis Poisson CNRS UMR 7013, Universit\'e de Tours, Universit\'e d\'Orl\'eans, Tours, 37200, France}

\date{\today}

\begin{abstract}
We investigate the effects of finite temperature and uniform proper acceleration on chiral symmetry restoration in the two-flavor Quark--Meson Model. The system is formulated in the co-accelerating Rindler frame, with the Kubo--Martin--Schwinger condition imposed with respect to Rindler time. The mesonic fields are treated at tree level, while quark fluctuations are included at one loop, retaining the dependence on the finite constituent quark mass. We consider both the chiral limit, and the physical case, in which chiral restoration proceeds through a smooth crossover. We determine the chiral condensate, constituent quark mass, thermal chiral susceptibility, and the main thermodynamic observables. Our numerical results show that acceleration strengthens chiral symmetry breaking at fixed temperature and delays its restoration, consistently realizing the acceleration-as-refrigeration mechanism. Consequently, both the critical temperature in the chiral limit and the pseudocritical temperature in the physical limit increase monotonically with acceleration and exhibit similar normalized dependences on acceleration. The thermal-susceptibility peak moves to higher temperature. Since the mechanical and Gibbs pressures differ in an accelerated ensemble, the entropy and specific heat are defined at fixed acceleration from the first law. These findings demonstrate that acceleration-induced refrigeration persists in the presence of explicit chiral symmetry breaking and finite constituent quark masses.

\end{abstract}

\maketitle

\section{Introduction}
\label{sec:introduction}

The thermodynamics and phase structures of strongly interacting matter under
non-inertial conditions have attracted considerable attention, particularly
because relativistic heavy-ion collisions may generate extremely large
acceleration~\cite{Barshay:1977hc, Barshay:1980, Kharzeev:2005iz, Kharzeev:2005qg, Prokhorov:2025vak, Zhong:2026ugc} and vorticity~\cite{Liang:2004ph, STAR:2017ckg, Becattini:2017gcx}. These effects
are not merely kinematic.  Rotation couples to angular momentum and
polarization, whereas uniform acceleration changes the class of observers for
which equilibrium is defined and introduces a causal horizon.  Consequently,
acceleration can modify the thermal response of quantum fields and may affect
the realization of chiral symmetry in the QCD medium.

To understand why acceleration can have a thermal meaning, consider an
observer moving with constant proper acceleration $a$ along the $z$ direction. In natural units, $\hbar=c=k_B=1$, the observer follows the hyperbolic trajectory
\begin{equation}
 \begin{aligned}
 t(\tau)&=\frac{1}{a}\sinh(a\tau),
 & \quad 
 z(\tau)&=\frac{1}{a}\cosh(a\tau),\\
 z^2-t^2&=\frac{1}{a^2}.&&
 \end{aligned}
\label{eq:rindler_trajectory}
\end{equation}
where $\tau$ is the proper time~\cite{Birrell:1982ix}.  The asymptotes $z=\pm t$ form the Rindler horizon: signals emitted from beyond this horizon cannot reach the accelerated observer.  The Minkowski vacuum is a pure quantum state for an inertial observer, but it contains entanglements between field degrees of freedom on
opposite sides of the horizon.  Since a uniformly accelerated observer has access to only one Rindler wedge, the inaccessible degrees of freedom must be traced out.  The state restricted to the accessible wedge is therefore mixed and has a thermal spectrum.  This is the Unruh effect~\cite{Unruh:1976db, Crispino:2007eb}, with temperature:
\begin{equation}
 T_{\mathrm U}=\frac{a}{2\pi}.
 \label{eq:unruh_temperature}
\end{equation}
No heat bath has been added to the Minkowski vacuum; the thermality arises from restricting the observables to one causally accessible wedge. In this sense, the Unruh effect is the flat-spacetime counterpart of Hawking radiation~\cite{Fulling:1972md,Davies:1974th}.

For terrestrial accelerations, the Unruh temperature is extraordinarily small:
$a\simeq9.8\,\mathrm{m\,s^{-2}}$ corresponds to
$T_{\mathrm U}\sim10^{-20}\,\mathrm{K}$.  The situation can be very different on
subnuclear length scales.  In the early stages of a heavy-ion collision,
characteristic decelerations may be comparable to the QCD scale, so that
$T_{\mathrm U}$ can reach tens of MeV~\cite{Kharzeev:2005iz,Kharzeev:2005qg,Prokhorov:2025vak}.
This estimate does not by itself prove that the collision fireball is a global
Rindler-equilibrium system.  It does, however, motivate the more basic field theoretical question addressed here: how does an accelerated thermal state
modify an order parameter for chiral symmetry breaking?

Thermal equilibrium under acceleration requires some care because a Rindler
system is spatially inhomogeneous.  Introducing the Rindler radial coordinate
$\xi$, normalized so that the reference observer is located at $\xi=1/a$, the
metric and the Tolman--Ehrenfest relation~\cite{Tolman:1930zza} may be written as
\begin{equation}
 \begin{aligned}
 ds^2&=(a\xi)^2d\tau^2-d\xi^2
       -d\boldsymbol{x}_{\perp}^{\,2},\\
 T_{\mathrm{loc}}(\xi)\sqrt{g_{00}(\xi)}
     &=T,\\
 T_{\mathrm{loc}}(\xi)&=\frac{T}{a\xi}.
 \end{aligned}
\label{eq:rindler_tolman}
\end{equation}
Here $T$ is the temperature measured along the reference worldline
$\xi=1/a$; it is not a spatially uniform temperature throughout the wedge.
Thus, $T$ and $a$ label a family of accelerated equilibrium states relative
to a specified observer.

The same point clarifies the role of the Kubo--Martin--Schwinger (KMS)
condition~\cite{Kubo:1957mj,Martin:1959jp}.  For an inertial thermal ensemble, KMS periodicity is defined with
respect to Minkowski time translations generated by the Hamiltonian.  For a
uniformly accelerated ensemble, equilibrium is instead defined with respect
to the boost flow, which is the time evolution seen by the co-accelerating
observer.  In Rindler coordinates, and with the spatial arguments held fixed,
the corresponding Euclidean correlator satisfies
\begin{equation}
 \begin{aligned}
 G_E(\tau_E+\beta)&=\zeta\,G_E(\tau_E),\\
 \beta&=\frac{1}{T},
 &
 \zeta&=
 \begin{cases}
 +1, & \text{bosons},\\
 -1, & \text{fermions}.
 \end{cases}
 \end{aligned}
\label{eq:rindler_kms}
\end{equation}
After Wick rotation to Euclidean Minkowski coordinates, the same boost flow
becomes a rotation around the origin of the Euclidean $(t_E,z)$ plane
\cite{Ambrus:2023smm}.  Therefore, imposing KMS periodicity in imaginary
Rindler time and imposing the corresponding angular identification in the
Euclidean Minkowski plane are two coordinate descriptions of the same
boost-generated thermal state. By contrast, imposing ordinary KMS periodicity
in imaginary Minkowski time defines an inertial Gibbs ensemble and is a
physically different construction.  The relevant question is consequently not
which coordinate system is used, but which time-evolution generator, vacuum
normalization, and set of observables define the ensemble.

The Unruh point has a particularly simple geometrical interpretation.  The
Euclidean geometry is smooth on the Rindler horizon only when the angular
period is $2\pi$, which gives the Unruh  temperature $T_{\mathrm U}$~\eqref{eq:unruh_temperature} such that $a\beta_{\mathrm U}=2\pi$, where $\beta_{\mathrm U} = 1/T_{\mathrm U}$ is the length of the compactified Euclidean time dimension at $T = T_{\mathrm U}$.

At this point, the thermal state defined by the boost generator agrees, within
the right Rindler wedge, with the restriction of the Minkowski vacuum
\cite{Unruh:1983ms}.  For a generic pair $(T,a)$ with $T\neq T_{\mathrm U}$, the
Euclidean Rindler geometry contains a conical singularity at the horizon.
Different prescriptions for the vacuum subtraction and for the thermodynamic
functional can then lead to apparently different acceleration-dependent
quantities.  This issue is central to the recent discussion comparing Rindler,
Euclidean, and optical-metric formulations~\cite{Benic:2015owa, Ambrus:2023smm, Chen:2026acceleration} and different renormalization schemes~\cite{Salluce:2024jlj, Zhu:2025pxh}. In particular, different constructions may encode different components of the energy--momentum tensor and need not define the same potential to be minimized. These formal choices must be specified before results obtained in different frameworks are compared.

Thus, the fate of the chiral transition in the accelerating frame depends on the renormalization prescription used to define physical variables. The ambiguity emerges in the very choice of vacuum renormalization point, which is independent of the presence of matter (or temperature) and pertinent to quantum field theory in general. For example, in $\lambda\phi^4$ theories, a Rindler subtraction leaves an explicit positive Unruh term in the curvature of the effective potential~\cite{Salluce:2024jlj}, while the acceleration dependence of the renormalized mass cancels this term when the parameters are matched to the same Minkowski vacuum~\cite{Hill:1985symmetry, Hill1986}. On the contrary, in the Fulling--Rindler ground state, the scalar fluctuations are suppressed, and the condensate increases with acceleration~\cite{Benic:2015owa}. This property is related to the early Unruh--Weiss observation, which states that all correlators in an interacting medium at a temperature that equals exactly the Unruh temperature, $T = T_{\mathrm U}$, should be equivalent to their counterparts in Minkowski vacuum at zero temperature~\cite{Unruh:1983ms}.

The nontrivial nature of the mentioned ambiguity is also highlighted by the simple observation that an accelerating medium, considered as an observer, perceives acceleration as thermal radiation that heats this medium~\cite{Unruh:1976db}. As a result, one could immediately come to the conclusion that acceleration works as a heating bath that should increase the intrinsic temperature of a phase transition instead of decreasing it. These considerations have been used in Refs.~\cite{Ohsaku:2004chiral, Ebert:2006acceleration, Castorina:2012yg, Casado-Turrion:2019unruh} to show that acceleration produces a heating, rather than cooling, effect.

In the present work, we adopt the co-accelerating Rindler construction, impose
KMS periodicity with respect to Rindler time, and normalize the
acceleration-dependent contribution with respect to the Minkowski vacuum.  We
do not attempt to settle all ambiguities associated with other choices of
vacuum, subtraction, or thermodynamic potential.  Once this prescription is
fixed, our purpose is to determine its consequences for chiral symmetry in the
Quark--Meson Model (QMM).

An important result within this prescription is the ``acceleration as refrigeration'' mechanism that has been obtained in the Minkowski-subtraction scheme in Ref.~\cite{Chernodub:2025ovo}.  For a massless field, or in the leading low-mass and high-temperature expansion, the combined temperature and acceleration dependence can be expressed through the common effective temperature:
\begin{equation}
 T_{\mathrm{eff}}^{2}
 =T^2-T_{\mathrm U}^2
 =T^2-\frac{a^2}{4\pi^2}.
 \label{eq:effective_temperature}
\end{equation}
At fixed $T$, increasing acceleration $a$ reduces the effective temperature $T_{\mathrm{eff}}$.  Thermal fluctuations that tend to restore a broken symmetry are consequently suppressed, so acceleration acts as an effective refrigeration mechanism. In other words, the Minkowski-subtracted correction therefore vanishes at $T=T_{\mathrm U}$, where the accelerated thermal state reproduces the Minkowski vacuum for observables in the Rindler wedge~\cite{Unruh:1983ms, Chernodub:2025ovo}. This mechanism was demonstrated for a scalar $\lambda\phi^4$ theory and for the Nambu--Jona-Lasinio (NJL) model in the chiral limit~\cite{Chernodub:2025ovo}, followed by a detailed discussion of the phase structure of infrared models of QCD in accelerating and rotating frames in Ref.~\cite{Zhu:2025pxh}. 

Near a second-order transition in the chiral limit, the leading-order
effective-temperature argument gives the simple scaling relation~\cite{Chernodub:2025ovo}:
\begin{equation}
 T_c(a)
 =\sqrt{T_c^2(0)+T_{\mathrm U}^2}
 =\sqrt{T_c^2(0)+\frac{a^2}{4\pi^2}}.
 \label{eq:model_critical_temperature}
\end{equation}
This equation is a useful benchmark, but it is not an exact identity for an arbitrary massive theory.  Its derivation uses the leading low-mass behavior near the critical point.  It therefore does not imply that every massive contribution at all values of $T$ and $a$ in all physical quantities can be obtained by the algebraic
replacement $T\to T_{\mathrm{eff}}$.

Recent lattice calculations, formulated both in the Minkowski~\cite{Chernodub:2024wis} and Rindler~\cite{Braguta:2026nfy, Braguta:2026mjr} reference frames for pure $SU(3)$ gauge theory, were performed at relatively weak accelerations $a$ that were insufficient to test the validity of Eq.~\eqref{eq:model_critical_temperature}. These first-principle results have revealed, however, that even weak acceleration leads to a softening of the deconfinement transition that changes, under acceleration, from a weak first-order transition to a smooth crossover. Experimentally, the effect of acceleration may potentially be seen in the dilepton production~\cite{Bandyopadhyay:2025evc}.

The QMM is a natural framework to extend and test this mechanism~\cite{Gell-Mann:1960mvl}.  It
contains the scalar and pseudoscalar mesonic degrees of freedom responsible
for the realization of chiral symmetry, together with dynamical quarks coupled
to the mesons through a Yukawa interaction.  In the mean-field approximation,
the expectation value $\sigma_0$ is the chiral order parameter and generates
the constituent quark mass,
\begin{equation}
 m_q=g\sigma_0\,. 
\label{eq:qmm_limits}
\end{equation}
The value of the parameter $h = 0$ corresponds to the chiral limit of the theory, while the physical limit is achieved at $h=f_\pi m_\pi^2 \neq 0$.

It is important to distinguish the chiral limit from the massless phase.  The condition $h=0$ removes explicit chiral symmetry breaking, but it does not force $m_q$ to vanish in the broken phase: whenever $\sigma_0\neq0$, the quarks remain dynamically massive. Only in the restored phase do $\sigma_0$, and hence $m_q$, continuously vanish in the mean-field chiral limit.

The physical limit addresses a separate question from the formal KMS and
vacuum ambiguities discussed above.  Setting $h\neq0$ does not select where the
KMS condition should be imposed and does not resolve discrepancies among
different accelerated ensembles.  Instead, it tests whether the refrigeration
mechanism obtained within a fixed prescription survives explicit chiral
symmetry breaking.  Since $h\neq0$ keeps the order parameter and the
constituent quark mass finite, the second-order transition is replaced by a
smooth crossover~\cite{Aoki:2006we}.  The relevant scale is then a pseudocritical temperature,
defined from the peak of an appropriate chiral susceptibility, and the ratio
$m_q/T$ need not be small throughout the crossover region.  The physical limit
therefore provides a direct test of the accuracy of the simple
$T_{\mathrm{eff}}$ description when the full mass dependence matters.

The paper is organized as follows. In Sec.~\ref{subsec:qmm_potential}, we address the thermodynamics of the QMM under uniform acceleration with the mesonic fields treated at tree level and the quarks integrated out at one loop in the co-accelerating Rindler frame. We retain the mass dependence of the fermionic Rindler spectral representation, in which the quark mass enters nonlinearly through modified Bessel functions of complex order  (Sec.~\ref{subsec:unruh_potential}). In the chiral limit, we first check analytically (Secs.~\ref{subsec:unruh_potential} and~\ref{sec:numerical_results}) that the QMM reproduces the acceleration-induced enhancement of spontaneous symmetry breaking and the critical-temperature scaling found in the scalar and NJL analyses.  In Sec.~\ref{sec:numerical_results}, we then turn on explicit chiral symmetry breaking and determine how a finite constituent mass modifies the order parameter, the chiral susceptibility defined in Sec.~\ref{subsec:gap_thermo}, and the pseudocritical temperature, and compare the resulting crossover line with the chiral critical line. This comparison separates two logically independent issues: the definition of the accelerated thermal state, which is fixed by our chosen prescription, and the dynamical effect of explicit chiral symmetry breaking, which is the principal extension studied here. We also compute the energy density, pressure, entropy, specific heat, trace anomaly, and acceleration susceptibility of the accelerated medium (Secs.~\ref{subsec:gap_thermo} and~\ref{sec:numerical_results}). Since the mechanical and Gibbs pressures differ in an accelerated ensemble, we define the entropy at fixed acceleration from the first law. The vacuum parametrization is given in Sec.~\ref{subsec:vacuum_param}, our conclusions are summarized in Sec.~\ref{sec:conclusions}, and the massless Unruh potential is derived in Appendix~\ref{app:V0}.

\section{Formalism}
\label{sec:formalism}

\subsection{The QMM Lagrangian and One-Loop Effective Potential}
\label{subsec:qmm_potential}

The Lagrangian density of the two flavor Quark--Meson Model (QMM) is
\begin{equation}
    \mathcal{L}
    =
    \bar{\psi}
    \left[
        i\gamma^\mu\partial_\mu
        -g\left(\sigma+i\gamma_5\vec{\tau}\cdot\vec{\pi}\right)
    \right]\psi
    +\mathcal{L}_M ,
    \label{eq:qmm_lagrangian}
\end{equation}
where $g$ is the Yukawa coupling, $\sigma$ is the scalar field, and $\vec{\pi}$ is the pseudoscalar isotriplet. The mesonic Lagrangian contains the kinetic terms and the potential responsible for spontaneous and explicit chiral symmetry breaking,
\begin{equation}
    \mathcal{L}_M
    =
    \frac{1}{2}\partial_\mu\sigma\,\partial^\mu\sigma
    +\frac{1}{2}\partial_\mu\vec{\pi}\cdot\partial^\mu\vec{\pi}
    -U_{\mathrm{tree}}(\sigma,\vec{\pi}) .
    \label{eq:mesonic_lagrangian}
\end{equation}

In the mean-field approximation, the mesonic fields are replaced by homogeneous classical mean fields, $\sigma\to\sigma_0$ and $\vec{\pi}\to0$. This generates a dynamical constituent quark mass~\eqref{eq:qmm_limits}, which depends on $T$ and $a$ through $\sigma_0$; its vacuum value is $m_q^{\mathrm{vac}}=gf_\pi$.

The tree-level mesonic potential is
\begin{equation}
    U_{\mathrm{tree}}(\sigma_0)=-\frac{m^2}{2}\sigma_0^2+\frac{\lambda}{4}\sigma_0^4-h\sigma_0 .
    \label{eq:tree_potential}
\end{equation}
This expression covers both limits considered below: $h{=}0$ defines the chiral limit, whereas $h=f_\pi m_\pi^2\neq0$ defines the physical limit. Here $\lambda$ is the quartic coupling and the mass parameter $m^2$ sets the curvature of the potential at the origin; both are renormalized parameters, fixed below once the vacuum loop is included.

To describe a medium undergoing uniform acceleration $a$ along the $z$ axis, we work in the right Rindler wedge and evaluate local thermodynamic quantities on the reference co-accelerating worldline. The one-loop mean-field effective potential is decomposed as
\begin{equation}
    V_{\eff}(\sigma_0;T,a) = U_{\mathrm{tree}}(\sigma_0)+V_{\vac}^{1}(m_q)+V_{\unruh}^{1}(m_q;T,a) .
    \label{eq:effective_potential_decomposition}
\end{equation}

The vacuum contribution $V_{\vac}^{1}(m_q)$ is evaluated in Minkowski space in dimensional regularization, $d=4-2\epsilon$. Before renormalization it reads
\begin{equation}
    V_{\vac}^{1,\mathrm{div}}(m_q)=\frac{N_cN_f}{16\pi^2}\,m_q^4\left[\frac{1}{\bar\epsilon}-\ln\left(\frac{m_q^2}{\mu^2}\right)+\frac{3}{2}\right],\label{eq:vacuum_divergent}
\end{equation}
where
\begin{equation}
    \frac{1}{\bar\epsilon}=\frac{1}{\epsilon}-\gamma_E+\ln 4\pi .
\end{equation}
The pole is proportional to $m_q^4=g^4\sigma_0^4$, i.e.\ it has the form of the quartic term in Eq.~\eqref{eq:tree_potential}, and is absorbed in the $\MSbar$ scheme into the bare quartic coupling,
\begin{equation}
    \lambda_B=\lambda-\frac{N_cN_fg^4}{4\pi^2}\,\frac{1}{\bar\epsilon} ,
    \label{eq:bare_lambda}
\end{equation}
where $\lambda$ is the renormalized coupling appearing in Eq.~\eqref{eq:tree_potential} and below. The remaining finite part is~\cite{Coleman:1973jx,Skokov:2010sf}
\begin{equation}
    V_{\vac}^{1}(m_q)=-\frac{N_cN_f}{16\pi^2}\,m_q^4\left[\ln\left(\frac{m_q^2}{\mu^2}\right)-\frac{3}{2}\right].\label{eq:vacuum_fermion_loop}
\end{equation}
We set $\mu=gf_\pi=m_q^{\mathrm{vac}}$, so that $\ln(m_q^2/\mu^2)=\ln(\sigma_0^2/f_\pi^2)$ vanishes at the vacuum $\sigma_0=f_\pi$. Here $\mu$ is the renormalization scale, not a quark chemical potential; the quark chemical potential is zero throughout this work.

The parameters $\lambda$ and $m^2$ are then fixed by requiring that $\sigma_0=f_\pi$ be a stationary point of $V_0 = U_{\mathrm{tree}}+V_{\vac}^{1}$ with curvature $m_\sigma^2$,
\begin{equation}
    \left.\frac{\partial V_0}{\partial\sigma_0}\right|_{\sigma_0=f_\pi}=0,
    \qquad
    \left.\frac{\partial^2V_0}{\partial\sigma_0^2}\right|_{\sigma_0=f_\pi}=m_\sigma^2 ,
    \label{eq:vacuum_conditions}
\end{equation}
together with $h=f_\pi m_\pi^2$. Since $V_{\vac}^{1}$ depends on $\sigma_0^2+\vec{\pi}^{\,2}$ only, the pion curvature is fixed by stationarity and $m_\pi^2=h/f_\pi$ holds exactly. Solving Eq.~\eqref{eq:vacuum_conditions} gives, for this choice of $\mu$, no finite shift of the quartic coupling,
\begin{equation}
    \lambda = \lambda_{\mathrm{tree}} = \frac{m_\sigma^2-m_\pi^2}{2f_\pi^2} ,
    \label{eq:lambda_tree}
\end{equation}
while the loop-induced correction is absorbed into $m^2$,
\begin{align}
    m^2 = m^2_{\mathrm{tree}} + \delta m^2 ,
    \qquad
    m^2_{\mathrm{tree}} = & \, \frac{m_\sigma^2}{2}-\frac{3m_\pi^2}{2}, \nonumber\\
    \qquad
    \delta m^2 = &\, \frac{N_cN_fg^4f_\pi^2}{4\pi^2} .
    \label{eq:m2_shift}
\end{align}
The shift $\delta m^2$ is finite: dimensional regularization generates no quadratic divergence, so it does not cancel a pole but restores the correct curvature of the potential at $f_\pi$.

The vacuum part of the effective potential used below is therefore
\begin{equation}
    \begin{aligned}
    V_0(\sigma_0) \equiv{}& U_{\mathrm{tree}}(\sigma_0) + V_{\vac}^{1}(\sigma_0) 
    \\
    ={}&-\frac{m^2_{\mathrm{tree}}+\delta m^2}{2}\,\sigma_0^2
    +\frac{\lambda_{\mathrm{tree}}}{4}\,\sigma_0^4-h\sigma_0
    \\
    &-\frac{N_cN_fg^4}{16\pi^2}\,\sigma_0^4
    \left[\ln\left(\frac{\sigma_0^2}{f_\pi^2}\right)-\frac{3}{2}\right],
    \end{aligned}
    \label{eq:renormalized_vacuum_potential}
\end{equation}
with $\delta m^2/2=N_cN_fg^4f_\pi^2/(8\pi^2)$. Hence the total vacuum contribution to the gap equation is
\begin{multline}
    \frac{\partial V_0}{\partial\sigma_0}=-\left(m^2_{\mathrm{tree}}+\delta m^2\right)\sigma_0+\lambda_{\mathrm{tree}}\sigma_0^3-h \\
    -\frac{N_cN_fg^4}{4\pi^2}\,\sigma_0^3\left[\ln\left(\frac{\sigma_0^2}{f_\pi^2}\right)-1\right].
    \label{eq:vacuum_gap}
\end{multline}
The contribution $V_{\unruh}^{1}$ denotes the medium-dependent fermionic contribution in the adopted accelerated ensemble. It is evaluated exactly in $m_q$, $T$ and $a$ from the representation derived in the next subsection. For $a\to0$ it reduces to the standard thermal potential,
\begin{multline}
    \lim_{a\to0}V_{\unruh}^{1}(m_q;T,a)=\Omega_q^{(T)}(m_q,T)=-\frac{2N_cN_fT^4}{\pi^2}\\
    {}\times\int_0^\infty dx\,x^2
    \ln\left[1+\exp\left(-\sqrt{x^2+\frac{m_q^2}{T^2}}\right)\right].
    \label{eq:thermal_potential_exact_mass}
\end{multline}

\subsection{Unruh Thermodynamic Potential}
\label{subsec:unruh_potential}

\subsubsection{Definition of renormalization points}

Here we define the Unruh thermodynamic potential $V^1_{\rm Unruh}$ for a free fermion with the mass $m_q$:
\begin{align}
	V^1_{\rm Unruh}(m_q;T,a) = & \, V^{0}_{\rm Unruh}(T,a) \nonumber \\
    & \, + \Delta V_{\rm Unruh}(m_q;T,a)\,.
    \label{eq:V_Unruh_sum}
\end{align}
Here $V^{0}_{\rm Unruh}(T,a) \equiv V^1_{\rm Unruh}(m_q=0;T,a)$ is the contribution to the free energy coming from massless fermions. Explicitly,
\begin{align}
	V^{0}_{\rm Unruh}(T,a) = - \frac{7 N_c N_f \pi^2}{180} & \,\biggl( T^2 - \frac{a^2}{4 \pi^2} \biggr) 
    \nonumber\\
    \times &\, \biggl( T^2 + \frac{17 a^2}{28 \pi^2} \biggr)\,.
    \label{eq:V0_Unruh}
\end{align}
This mass-independent term does not enter the gap equation. It must nevertheless be retained in the full potential when calculating the mechanical pressure, energy density, and acceleration susceptibility; it contributes to the equation of state. 

The term $\Delta V_{\rm Unruh}$ in Eq.~\eqref{eq:V_Unruh_sum} takes into account the effect of the mass. This quantity is fixed by the following conditions:
\begin{itemize}
    \item[(i)] The finite-mass correction to the potential vanishes,
\begin{align}
    \Delta V_{\rm Unruh}(m_q=0;T,a) = 0\,,
\end{align}
    for a vanishing fermion mass $m_q=0$. This condition comes from the very definition of the massive term.
    
    \item[(ii)] The finite-mass correction vanishes,
\begin{align}
  \Delta  V_{\rm Unruh}(m_q;T = T_{\mathrm U},a) = 0\,,
  \label{eq:Unruh_Weiss_condition}
\end{align}
    when the temperature $T$ equals the Unruh temperature $T_{\mathrm U} = a/(2\pi)$. This condition comes from the Unruh--Weiss observation~\cite{Unruh:1983ms}.
\end{itemize}

The physical properties of interacting quantum field theory depends on the renormalization scheme used in the determination of the meaningful finite-valued physical observables~\cite{Salluce:2024jlj,Zhu:2025pxh}. In our work, we adopt the Minkowski-vacuum renormalization.

\subsubsection{Basic definitions}

We consider a four-component Dirac field in $3 + 1$ dimensions, at zero chemical potential, with a uniform mass $m_q \geq 0$ and the quark degeneracy $N_c N_f$. The two spin states and both particles and antiparticles are included explicitly. We use the natural units with $\hbar = c = k_{\mathrm B} = 1$. We work in the right Rindler wedge with the metric given in Eq.~\eqref{eq:rindler_tolman}, and introduce the dimensionless Rindler time $\eta = a\tau$. We take the observer at the Rindler coordinate $\xi = 1/a$, where $a>0$ is the proper acceleration and $\tau$ is the observer's proper time. A positive boost frequency $\nu$, conjugate to $\eta$, corresponds to the local energy $E = a\nu$. We list useful relations:
\begin{align}
 n_\alpha(\nu) = \frac{1}{e^{\alpha\nu}+1}\,,\,\,\,
 n_{\mathrm U} (\nu) = n_{2\pi}(\nu) \equiv \frac{1}{e^{2 \pi \nu}+1}.\label{eq:list_of_relations}
\end{align}
Here $\alpha=a/T$ where $T$ is the temperature at the reference worldline $\xi=1/a$. One can extend this temperature to all the space using the Tolman-Ehrenfest relation given in Eq.~\eqref{eq:rindler_tolman}.

\subsubsection{Normalized Dirac modes}

We follow here, for example, Ref.~\cite{Bellucci2023} with adapted definitions. We use the definition $\omega_\perp = \sqrt{p_\perp^2+m_q^2}$ for transverse energy and also $A = \gamma^{0} \gamma^{1}$ and $\Pi_\pm=(1 \pm A)/2$ for Minkowski tangent-space gamma matrices.

The normalized positive and negative boost-frequency modes can be chosen as \cite[Eqs.~(2.24)--(2.30)]{Bellucci2023}
\begin{align}
 u_{\nu,{\boldsymbol p},s} & \, = {\mathcal N}\,e^{-i\nu\eta+i{\boldsymbol p}\cdot{\boldsymbol x}_\perp}
       K_{i\nu-A/2}(\omega_\perp\xi)\chi_s^{(+)}\,,\\
 v_{\nu,{\boldsymbol p},s} & \, = {\mathcal N} \,e^{i\nu\eta+i{\boldsymbol p}\cdot{\boldsymbol x}_\perp}
       K_{i\nu+A/2}(\omega_\perp\xi)\chi_s^{(-)}\,,\\
 |{\mathcal N}|^2 & \,= \frac{\omega_\perp\cosh(\pi\nu)}{2\pi^4}\,.
 \label{eq:modes_u_v}
\end{align}
The $\chi_s^{(\pm)}$ spinors satisfy the orthonormalization condition, $\chi_s^\dagger\chi_{s'} = \delta_{ss'}$ as well as the completeness relation:
\begin{align}
    \sum_{s=1}^2 \chi_s^{(\pm)} \chi_s^{(\pm)\dagger} = P \equiv 
    \frac{1}{2} \left[1 - \frac{i\gamma^{1}(\boldsymbol{\gamma}_\perp \cdot
    {\boldsymbol p}+m_q)}{\omega_\perp} \right]\,.
\label{eq:projector_K_modes}
\end{align}

Let us denote: $K_\pm(z) = K_{1/2 \pm i\nu}(z)$. Then, one can take a trace:
\begin{align}
	{\mathrm{Tr}}_4 \left[ K_{i\nu-A/2}^{\dagger}(z)\gamma^{0} K_{i\nu-A/2}(z)P\right] = \frac{2m_q}{\omega_\perp} {\mathrm{Im}}\, K_+(z)^2\,,
\end{align}
or the normalization:
\begin{align}
	\sum_s {\bar u}_s u_s = - \sum_s {\bar v}_s v_s
   = \frac{m_q\cosh(\pi\nu)}{\pi^4}{\mathrm{Im}}\, K_+(\omega_\perp\xi)^2\,,
\end{align}

\subsubsection{Renormalized chiral condensate}

Let us denote an unrenormalized condensate as
\begin{align}
	C_{\rm unren} = \langle\bar\psi\psi\rangle\,.
\end{align}
The medium contribution to the condensate, normalized to the Minkowski vacuum, is:
\begin{align}
 \Delta C_{\rm Unruh}(m_q;T,a) = &\, \langle\bar\psi\psi\rangle_\alpha - \langle\bar\psi\psi\rangle_{\mathrm{Mink}} 
 \nonumber \\
 = &\, C_\alpha(m_q;T,a) - C_{\mathrm U}(m_q;a)\,.
\label{eq:subtraction_condensate}
\end{align}
Here $C_\alpha(m_q;T,a)\equiv\langle\bar\psi\psi\rangle_\alpha$ is the unrenormalized condensate evaluated with the occupation $n_\alpha(\nu)$, and $C_{\mathrm U}(m_q;a)$ is the same quantity evaluated with the Unruh occupation $n_{2\pi}(\nu)$, i.e., at $T=T_{\mathrm U}$ for the same $a$. The subtraction is the Minkowski-vacuum contribution. The normalization is, therefore:
\begin{align}
	\Delta C_{\rm Unruh}(m_q;T_{\mathrm U},a) = 0\,.
\end{align}
This scheme refers to the contribution relative to the Minkowski vacuum, which is motivated by the fact that the restriction of the Minkowski vacuum to the wedge is a boost KMS state with $\alpha \equiv a/T = 2\pi$ \cite{Bisognano1976, Unruh:1976db}. Notice that the Minkowski-vacuum condensate itself is not forced to vanish in this renormalization scheme.  

At zero chemical potential the particle and antiparticle occupation numbers are both equal to $n_\alpha$. Then, the unrenormalized expectation value of the chiral condensate is given by the sum over particles and antiparticles:
\begin{align}
 C_\alpha = &\, N_c N_f \int_0^\infty{\mathrm d}\nu\int{\mathrm d}^2p_\perp \nonumber\\
  &\, \times \sum_s\bigl[n_\alpha\bar u_su_s + (1- n_\alpha)\bar v_s v_s\bigr]\,.
 \label{eq:unrenormalized_cond_a}
\end{align}

Applying the renormalization of Eq.~\eqref{eq:subtraction_condensate}, one gets:
\begin{align}
 \Delta C_{\rm Unruh}(m_q;T,a) = &\, \frac{4 N_c N_f m_q}{\pi^3}\int_0^\infty{\mathrm d}\nu \, \cosh(\pi\nu)\nonumber\\
       &\, \times [n_\alpha(\nu)-n_{\mathrm U}(\nu)] I_M(m_q, \nu;a)\,\label{eq:Delta_C},\\
 I_M(m_q, \nu;a) = &\, \int_0^\infty p_\perp {\mathrm d} p_\perp\,
       {\mathrm{Im}} \left[ K^2_{1/2+i\nu}\!\left(\frac{\omega_\perp}{a}\right)
       \right] \nonumber\\
       = &\, \int_0^\infty \frac{p_\perp {\mathrm d} p_\perp}{2i} 
       \Bigl[K_+^2\!\left(\frac{\omega_\perp}{a}\right) - K_-^2\!\left(\frac{\omega_\perp}{a}\right) \Bigr]\,. \label{eq:I_M}
\end{align}

Now, we use the definition:
\begin{align}
	\Delta C_{\rm Unruh}(m_q;T,a) = \frac{\partial}{\partial m_q} \Delta V_{\rm Unruh}(m_q;T,a)\,,
\end{align}
so that we get the Unruh thermodynamic potential:
\begin{align}
	\Delta V_{\rm Unruh}(m_q;T,a) = \int_0^{m_q} {\mathrm d}m' \, \Delta C_{\rm Unruh}(m';T,a)\,,
    \label{eq:DeltaV_integral}
\end{align}
or
\begin{multline}
	\Delta V_{\rm Unruh}(m_q;T,a) =  \frac{4 N_c N_f}{\pi^3}\int_0^{m_q} {\mathrm d}m'\, m' \int_0^\infty{\mathrm d}\nu \, \\
       \times \int_0^\infty p_\perp {\mathrm d} p_\perp  \cosh(\pi\nu) [n_\alpha(\nu)-n_{\mathrm U}(\nu)]\\
       \times {\mathrm{Im}} \left[ K^2_{1/2+i\nu}\!\left(\frac{\omega_\perp(p_\perp, m')}{a}\right)
       \right] \,,
\end{multline}
or (an integration by parts):
\begin{align}
& \, \Delta V_{\rm Unruh}(m_q;T,a) =-2N_c N_f \int_0^\infty{\mathrm d}\nu\int_0^\infty p_\perp {\mathrm d} p_\perp 
    \nonumber\\
    &\, \times \rho_\psi(\nu,p_\perp, m_q;a) \left[ \frac{\ln(1+e^{-\alpha\nu})}{\alpha} -\frac{\ln(1+e^{-2\pi\nu})}{2\pi}\right]\,,
\end{align}
where
\begin{align}
	 \rho_\psi(\nu,p_\perp,m_q;a) = &\, -\frac{2}{\pi^3} \partial_\nu \biggl[ \cosh(\pi\nu) \int_0^{m_q} {\mathrm d}m'\,m'\, 
     \nonumber \\
&\, {\mathrm{Im}}\, K_{1/2+i\nu}^2\left(\frac{\omega_\perp(p_\perp, m')}{a}\right) \biggr]\,,
\end{align}
where $\omega_\perp(p_\perp, m') = \sqrt{p^2_\perp+m'^2}$.

The same Minkowski-normalized medium condensate can also be written as follows:
\begin{align}
	&\,\Delta C_{\rm Unruh}(m_q;T,a) =   \frac{4 N_c N_f m_q}{\pi^3} \int_0^\infty{\mathrm d}\nu \, 
    \int_0^\infty p_\perp {\mathrm d} p_\perp \nonumber\\
       & \, \times \cosh(\pi\nu) \left[\frac{1}{e^{\alpha\nu}+1} - \frac{1}{e^{2 \pi \nu}+1}\right]
       \nonumber\\
       & \, \times {\mathrm{Im}} \left[ K^2_{1/2+i\nu}\!\left(\frac{\omega_\perp(p_\perp, m_q)}{a}\right)
       \right] \,.
\end{align}

\subsubsection{Regularity at $T \sim T_{\mathrm U}$}

The leading small-mass behavior follows directly from Eqs.~\eqref{eq:Delta_C}-\eqref{eq:I_M}. At $m_q\to0$ we set $\omega_\perp=p_\perp=as$  in the Bessel function and use~\cite{Gradshteyn}
\begin{equation}
    \int_0^\infty{\mathrm d}s\,s\,K_\kappa^2(s)=\frac{\pi\kappa}{2\sin(\pi\kappa)}\,,
\end{equation}
which for $\kappa=\tfrac12+i\nu$ gives
\begin{equation}
    {\mathrm{Im}}\int_0^\infty{\mathrm d}s\,s\,K^2_{1/2+i\nu}(s)=\frac{\pi\nu}{2\cosh(\pi\nu)}\,.
\end{equation}
The factor $\cosh(\pi\nu)$ cancels, and the remaining frequency integral is elementary:
\begin{align}
    \frac{\Delta C_{\rm Unruh}}{N_cN_f}
    &=\frac{2 m_q a^2}{\pi^2}\int_0^\infty{\mathrm d}\nu\,\nu\,
    \bigl[n_\alpha(\nu)-n_{\mathrm U}(\nu)\bigr]+O(m_q^2)\nonumber\\
    &=\frac{m_q}{6}\bigl(T^2-T_{\mathrm U}^2\bigr)+O(m_q^2)\,.
    \label{eq:DeltaC_small_mass}
\end{align}
Integrating with respect to $m_q$ gives
\begin{equation}
    \frac{\Delta V_{\rm Unruh}}{N_cN_f}=\frac{m_q^2}{12}\bigl(T^2-T_{\mathrm U}^2\bigr)+O(m_q^3)\,.
    \label{eq:DeltaV_small_mass}
\end{equation}
The contribution is regular around $T=T_{\mathrm U}$ and satisfies condition~\eqref{eq:Unruh_Weiss_condition} manifestly. Its acceleration-dependent part, $-N_cN_fa^2m_q^2/(48\pi^2)$, reproduces the result of Ref.~\cite{Chernodub:2025ovo}.

\subsection{Gap Equation, Chiral Susceptibility and Thermodynamic Quantities}
\label{subsec:gap_thermo}

For $h\neq0$, chiral symmetry is explicitly broken and the transition is a
smooth crossover. The equilibrium value $\bar{\sigma}_0(T,a)$ is determined
by\footnote{We denote by $\sigma_0$ the homogeneous mean field, which is varied in the effective potential, and by $\bar\sigma_0(T,a)$ its equilibrium value, determined by the gap equation~\eqref{eq:gap_equation_compact}.}
\begin{equation}
    \left.
    \frac{\partial V_{\eff}(\sigma_0;T,a)}
         {\partial\sigma_0}
    \right|_{\sigma_0=\bar{\sigma}_0}
    =0 .
    \label{eq:gap_equation_compact}
\end{equation}

We follow the stationary branch continuously connected to the physical vacuum and require positive curvature in the physical crossover calculation. The one-loop potential contains a negative $\sigma_0^4\ln\sigma_0^2$ term and is not bounded below at arbitrarily large fields. The calculation therefore selects the physical local minimum in the studied field range; it does not assume an unrestricted global minimum.
Using Eq.~\eqref{eq:vacuum_fermion_loop}, the explicit gap equation becomes
\begin{equation}
    \frac{\partial V_0}{\partial\sigma_0}+\frac{\partial V_{\unruh}^{1}}{\partial\sigma_0}=0 .
    \label{eq:gap_equation_explicit}
\end{equation}

Since $V^{0}_{\rm Unruh}$ is independent of $m_q$ and $\Delta V_{\rm Unruh}$ is the mass integral of the medium condensate, Eq.~\eqref{eq:DeltaV_integral}, the medium part of the gap equation follows directly from Eq.~\eqref{eq:Delta_C}:
\begin{multline}
    \frac{\partial V^1_{\rm Unruh}}{\partial\sigma_0}
    = g\,\Delta C_{\rm Unruh}(m_q;T,a)\Big|_{m_q=g\sigma_0}\\
    = \frac{4N_cN_f g^2\sigma_0}{\pi^3}\int_0^\infty{\mathrm d}\nu\,\cosh(\pi\nu)\\
    \times\bigl[n_\alpha(\nu)-n_{\mathrm U}(\nu)\bigr]\, I_M(g\sigma_0,\nu;a)\,.
\label{eq:medium_derivative_general}
\end{multline}

The pseudocritical temperature is defined by the maximum of the thermal chiral
susceptibility. Differentiating the gap equation implicitly gives the thermal chiral susceptibility
\begin{equation}
    \chi_T(T,a)
    \equiv
    -\frac{\partial\bar{\sigma}_0(T,a)}{\partial T}
    =
    \left.
    \frac{
        \partial^2V_{\eff}/(\partial\sigma_0\partial T)
    }{
        \partial^2V_{\eff}/\partial\sigma_0^2
    }
    \right|_{\sigma_0=\bar{\sigma}_0}.
    \label{eq:thermal_chiral_susceptibility}
\end{equation}
We identify $T_{\mathrm{pc}}(a)$ from the maximum of
$\chi_T(T,a)$. In the chiral limit, $h=0$, the corresponding second-order
critical temperature is instead determined by the vanishing curvature of the
effective potential at the symmetric minimum.

The temperature derivatives defining $\chi_T$ are taken at a fixed proper acceleration $a$. This is the thermal susceptibility, equivalently the inflection-point criterion for $\bar\sigma_0(T,a)$; it should be distinguished from the response to the source $h$, $\chi_h = (\partial\bar\sigma_0/\partial h)_{T,a}$, whose maximum need not occur at the same temperature in a crossover.

At vanishing chemical potential, the thermodynamic observables are evaluated at the equilibrium solution $\bar{\sigma}_0(T,a)$ of the gap equation. In an accelerated ensemble, the mechanical pressure and the thermodynamic pressure are distinct, and the definition of the entropy must therefore be specified.

The mechanical quantities are components of the energy--momentum tensor at the reference worldline, normalized to the Minkowski vacuum. The energy density is
\begin{equation}
\begin{aligned}
 \Delta\varepsilon(T,a)={}&V_0(\bar\sigma_0)-V_0(f_\pi)+\Delta\varepsilon_q(m_q;T,a),\\
 \Delta\varepsilon_q={}&\frac{4N_cN_fa}{\pi^3}\int_0^\infty{\mathrm d}\nu\,\nu\cosh(\pi\nu)
 \bigl[n_\alpha(\nu)-n_{\mathrm U}(\nu)\bigr]\\
 &\times\int_0^\infty p_\perp{\mathrm d}p_\perp\,\omega_\perp
 \left|K_{1/2+i\nu}\!\left(\frac{\omega_\perp}{a}\right)\right|^2,
\end{aligned}
\label{eq:energy_density_modes}
\end{equation}
which is obtained by weighting each Rindler mode with its local energy $E=a\nu$. We find numerically that the pressure obtained from the effective potential,
\begin{equation}
 \Delta p(T,a)=-\bigl[V_{\eff}(\bar\sigma_0;T,a)-V_0(f_\pi)\bigr],
 \label{eq:stress_pressure}
\end{equation}
is isotropic and coincides with the stress-tensor pressure $\langle T^{ii}\rangle$ for all $m_q$, $T$ and $a$. We therefore report $\Delta p$, $\Delta\varepsilon$ and $\Delta I=\Delta\varepsilon-3\Delta p$ as stress-tensor quantities.

The stress-tensor pressure is not a thermodynamic generating function at fixed $a$. The entropy $(\partial\Delta p/\partial T)_a$ does not reproduce the energy density through $\Delta\varepsilon=-\Delta p+Ts$. For massless quarks, per Dirac field, this construction misses the energy density by $-a^2T^2/36+17a^4/(720\pi^2)$. Instead, we define the entropy from the first law, $T\,{\mathrm d}s={\mathrm d}\Delta\varepsilon$, at fixed acceleration with the energy density of Eq.~\eqref{eq:energy_density_modes}:
\begin{equation}
\begin{aligned}
 C_V(T,a)&=\left(\frac{\partial\Delta\varepsilon}{\partial T}\right)_a,\\
 s(T,a)&=\int_{T_{\mathrm U}}^{T}\frac{{\mathrm d}T'}{T'}\,C_V(T',a),\\
 c_s^2(T,a)&=\frac{s}{C_V}.
\end{aligned}
\label{eq:thermodynamic_observables}
\end{equation}

\begin{figure*}
    \includegraphics[width=\linewidth]{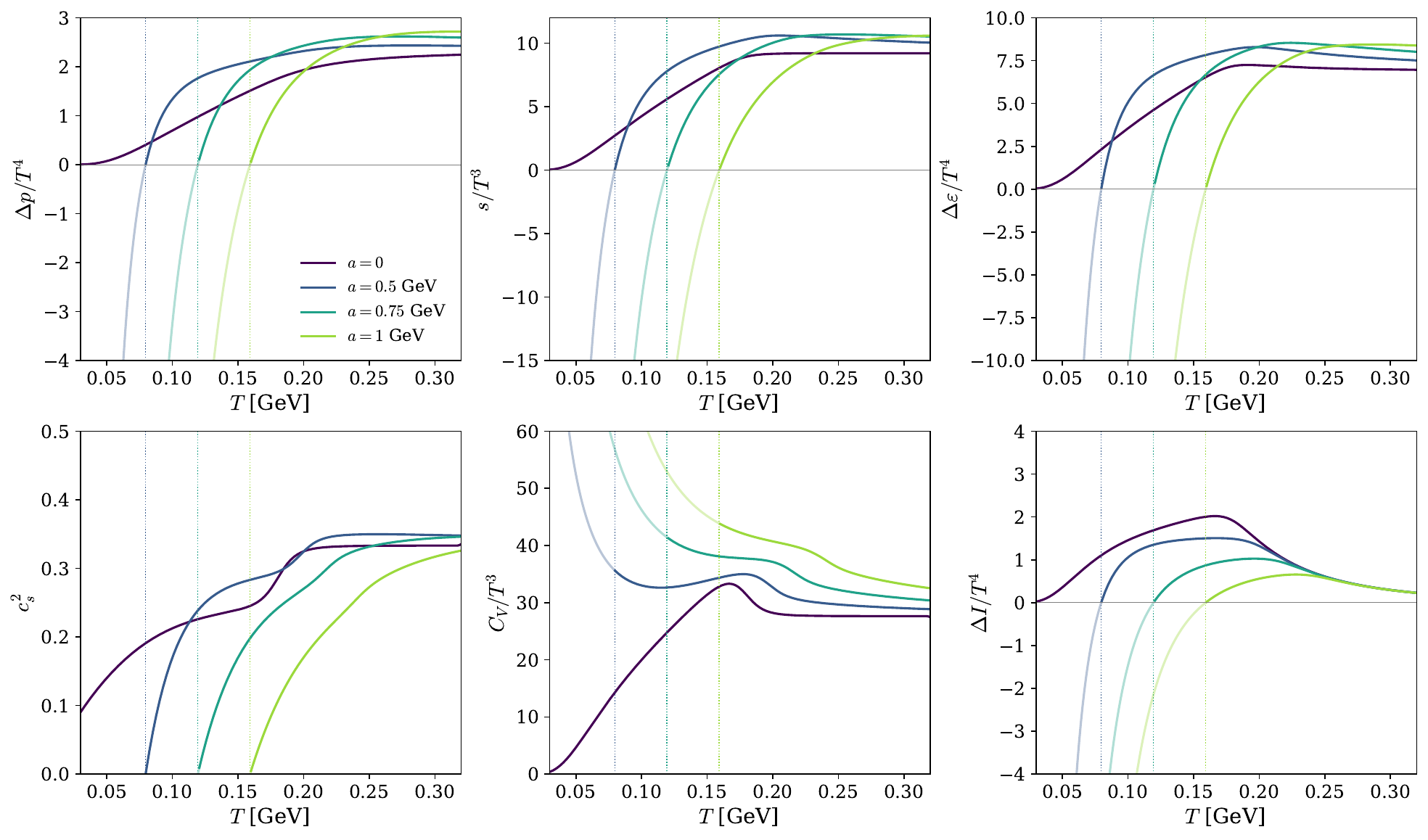}
    \caption{Thermodynamic observables of the QMM with the full mass dependence of the one-loop Rindler quark contribution for $a=0$, $0.5$, $0.75$, and $1\,\mathrm{GeV}$. The vertical dotted lines mark $T_{\mathrm U}=a/(2\pi)\simeq79.6$, $119.4$, and $159.2\,\mathrm{MeV}$ for the accelerated cases. Top row: normalized mechanical pressure $\Delta p/T^4$, entropy density $s/T^3$ defined by Eq.~\eqref{eq:thermodynamic_observables}, and normalized stress-tensor energy density $\Delta\varepsilon/T^4$. The plotted mechanical pressure does not satisfy $\Delta\varepsilon=-\Delta p+Ts$ at $a\neq0$. The identity $\Delta\varepsilon=-p_G+Ts$ holds with the Gibbs pressure $p_G$ of Eq.~\eqref{eq:gibbs_pressure}, which is not shown. Bottom row: the thermodynamic ratio labeled $c_s^2=s/C_V$ in the plot, specific heat $C_V/T^3$, and normalized trace anomaly $\Delta I/T^4=(\Delta\varepsilon-3\Delta p)/T^4$, built from the mechanical pressure. All temperature derivatives are at fixed proper acceleration $a$. The ratio $s/C_V$ equals $({\mathrm d}p_G/{\mathrm d}\Delta\varepsilon)_a$; its interpretation as a dynamical sound speed is not established here. In $\Delta p$, $\Delta\varepsilon$, and $\Delta I$, the symbol $\Delta$ denotes Minkowski-vacuum subtraction, and $\Delta p=\Delta\varepsilon=0$ at $T=T_{\mathrm U}$. Faded segments below $T_{\mathrm U}$ are mathematical continuations. In the displayed continuation, the chosen entropy is negative while $C_V$ remains positive.}
    \label{fig:thermodynamics_panel}
\end{figure*}

The symbol $c_s^2$ in Fig.~\ref{fig:thermodynamics_panel} denotes the ratio $s/C_V$ defined here. Along this fixed-$a$ equilibrium family it equals $({\mathrm d}p_G/{\mathrm d}\Delta\varepsilon)_a$, with the Gibbs pressure $p_G$ defined below in Eq.~\eqref{eq:gibbs_pressure}. Interpreting this ratio as the propagation speed of a physical sound mode in the accelerated, spatially inhomogeneous state requires a separate dynamical analysis; the equilibrium calculation by itself does not establish that identification. Equivalently, $s=(\partial p_G/\partial T)_a$ and $\Delta\varepsilon=-p_G+Ts$, where $p_G$ is the thermodynamic pressure,
\begin{equation}
 p_G(T,a)=T\int_{T_{\mathrm U}}^{T}{\mathrm d}T'\,\frac{\Delta\varepsilon(T',a)}{T'^2}.
 \label{eq:gibbs_pressure}
\end{equation}
For massless quarks, per Dirac field, the entropy of Eq.~\eqref{eq:thermodynamic_observables},
$s_0\equiv s(T,a)|_{m_q=0}$, and the difference between the two pressures are
\begin{equation}
\begin{aligned}
 s_0&=\frac{7\pi^2T^3}{45}+\frac{a^2T}{12}-\frac{11a^3}{180\pi},\\
 p_G-\Delta p&=\frac{a^2T^2}{36}+\frac{17a^4}{720\pi^2}-\frac{11a^3T}{180\pi}.
\end{aligned}
\label{eq:massless_gibbs}
\end{equation}
The two pressures coincide at $a=0$ and at $T=T_{\mathrm U}$. The integration constant in $s$ is fixed by $s(T_{\mathrm U},a)=0$, consistent with the Minkowski-vacuum normalization of $\Delta\varepsilon$ and $\Delta p$. In the massless example, setting this thermodynamic entropy to zero at $T=0$ instead would add the finite constant $11a^3/(180\pi)$ per species of the Dirac field. This is a normalization choice for the entropy defined above and is not, by itself, a calculation of the full entanglement entropy of the wedge. The mass and chiral observables are obtained from the stationary effective potential before constructing $p_G$ from the equilibrium energy density. Thus, changing the integration constant of the entropy does not change $m_q(T,a)$, $\chi_T$, or $T_{\rm pc}(a)$; $p_G$ is not substituted for $-V_{\rm eff}$ in the gap equation.

In addition to the usual thermodynamic quantities, we will also evaluate the acceleration susceptibility, which is defined as
\begin{equation}
    \begin{aligned}
        \chi_a(T)&\equiv \left.\frac{\partial\Delta p(T,a)}{\partial a^2}\right|_{T,\,a=0}.
    \end{aligned}
    \label{eq:acceleration_susceptibility}
\end{equation}

We define $\chi_a$ through the stress-tensor pressure $\Delta p$ rather than
through $p_G$. Because $\Delta p$ is evaluated on the solution of the gap equation, the
implicit dependence of the equilibrium mass on $a^2$ drops out. $\chi_a$ is then the
$a^2$-curvature of the same potential that determines $m_q$, $\chi_T$ and $T_{\rm pc}(a)$,
evaluated at a single temperature. Since $\Delta p$ coincides with $\langle T^{ii}\rangle$,
$\chi_a$ is also the transverse-pressure coefficient of the second-order covariant
density-operator expansion, and equals $N_cN_fT^2/72$ for massless quarks. The
corresponding derivative of $p_G$ is a temperature integral of the energy-density
response over all lower temperatures, including the crossover region. For massless
quarks it is three times larger, and $p_G$ itself contains odd powers of $a$. Our
definition therefore isolates the local pressure response at temperature $T$.

\subsection{Vacuum Parametrization}
\label{subsec:vacuum_param}

At the tree level, the parameters $\{g,\lambda,v^2,h\}$ can be related to the vacuum inputs $\{f_\pi, m_\pi, m_\sigma, m_q^{\mathrm{vac}}\}$.

The auxiliary parameter $v^2$ used in this subsection is defined by $m_{\rm tree}^2=\lambda v^2$, so that the Mexican-hat form of the tree potential agrees with Eq.~\eqref{eq:tree_potential} up to a field-independent constant. With the vacuum loop included, the quadratic parameter in that equation is $m^2=\lambda v^2+\delta m^2$. This is the usual tree-level, or no-sea, parametrization. If the renormalized fermion vacuum term $V_{\vac}^{1}$ is retained in the numerical potential, the same observables must instead be imposed as renormalization conditions on the full vacuum potential, including the corresponding counterterms. Mixing the one-loop vacuum potential with unmodified tree-level parameter relations is not self-consistent.

At $T=a=0$, parity implies $\langle \vec{\pi} \rangle=0$, whereas $\langle\sigma\rangle=f_\pi$. For the tree-level potential,
\begin{equation}
    \lambda(f_\pi^2-v^2)f_\pi-h=0 .
    \label{eq:gap_vacuum}
\end{equation}
The tree-level curvature masses are
\begin{align}
    m_\pi^2&=\left.\frac{\partial^2U_{\mathrm{tree}}}{\partial\pi_i^2}
    \right|_{\mathrm{vac}}=\lambda(f_\pi^2-v^2),\label{eq:pion_mass}\\
    m_\sigma^2&=\left.\frac{\partial^2U_{\mathrm{tree}}}{\partial\sigma^2}
    \right|_{\mathrm{vac}}=\lambda(3f_\pi^2-v^2)=m_\pi^2+2\lambda f_\pi^2 .
    \label{eq:sigma_mass}
\end{align}
Consequently,
\begin{align}
    h & = f_\pi m_\pi^2,
    \label{eq:h_param}
    \\
    \lambda&=\frac{m_\sigma^2-m_\pi^2}{2f_\pi^2},
    \label{eq:lambda_param}
    \\
    v^2 & = 
    f_\pi^2-\frac{m_\pi^2}{\lambda},
    \label{eq:v_param}
    \\
    g & = \frac{m_q^{\mathrm{vac}}}{f_\pi}\,.
    \label{eq:yukawa_param}
\end{align}

For the input values used here, the tree-level parameters are summarized in
Table~\ref{tab:parameters_audit}.
\begin{table}[htbp]
    \centering
    \begingroup
    \scriptsize
    \setlength{\tabcolsep}{3pt}
    \caption{\label{tab:parameters_audit}Vacuum inputs and couplings for the physical and separately fitted chiral cases. The one-loop calculation uses the finite quadratic-parameter shift of Eq.~\eqref{eq:m2_shift}.}
    \begin{tabular}{lccc}
        \hline\hline
        Quantity & Symbol & Physical limit & Chiral limit \\
        \hline
        Pion decay constant
            & $f_\pi$ & $93.0\,\mathrm{MeV}$ & $93.0\,\mathrm{MeV}$\\
        Physical pion mass
            & $m_\pi$ & $135.0\,\mathrm{MeV}$ & $0$\\
        Sigma meson mass
            & $m_\sigma$ & $600.0\,\mathrm{MeV}$ & $600.0\,\mathrm{MeV}$\\
        Constituent quark mass
            & $m_q^{\mathrm{vac}}$ & $300.0\,\mathrm{MeV}$ & $300.0\,\mathrm{MeV}$\\
        \hline
        Yukawa coupling
            & $g$ & $3.2258$ &$3.2258$\\
        Quartic self-coupling
            & $\lambda$
            & $19.7581$\ & $20.811$\\
        Explicit-breaking parameter
            & $h$ & $1.6949\times10^6\,\mathrm{MeV}^3$ & $0$\\
        \hline\hline
    \end{tabular}
    \endgroup
    \label{tab:parameters}
\end{table}

The numerical calculation retains the finite shift in Eq.~\eqref{eq:m2_shift}. For the physical inputs, the renormalized quadratic parameter is $m^2=0.2950\,\mathrm{GeV}^2$, while the separately parametrized chiral limit gives $m_{\rm chiral}^2=0.3223\,\mathrm{GeV}^2$. Both columns keep $f_\pi$, $m_\sigma$, and $m_q^{\rm vac}$ fixed, so taking $m_\pi\to0$ also readjusts $m^2$ and $\lambda$. Consequently, comparing the two plotted limits is not the same as setting only $h\to0$ at fixed renormalized couplings.

\section{Numerical Results}
\label{sec:numerical_results}

\begin{figure*}
    \includegraphics[width=\linewidth]{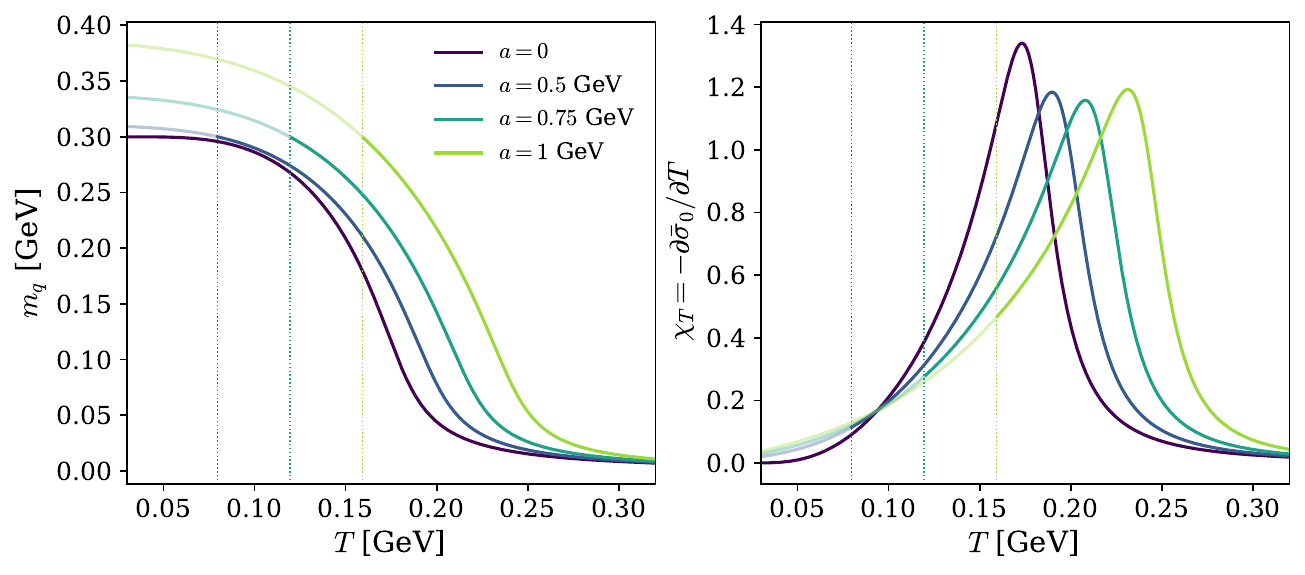}
    \caption{Chiral observables with the full mass dependence of the one-loop Rindler quark contribution for $a=0$, $0.5$, $0.75$, and $1\,\mathrm{GeV}$. Vertical dotted lines mark the accelerated Unruh temperatures $T_{\mathrm U}=a/(2\pi)\simeq79.6$, $119.4$, and $159.2\,\mathrm{MeV}$. Left: constituent quark mass $m_q=g\bar\sigma_0$. Right: the thermal susceptibility \eqref{eq:thermal_chiral_susceptibility}, whose maximum defines the pseudocritical temperatures of the crossover transitions at $T_{\rm pc}\simeq173$, $190$, $208$, and $231\,\mathrm{MeV}$, respectively. At $T=T_{\mathrm U}$, the medium contribution vanishes and $m_q(T_{\mathrm U},a)=m_q^{\rm vac}=300\,\mathrm{MeV}$. The faded segments below $T_{\mathrm U}$, where the mass exceeds its vacuum value, are mathematical continuations.}
    \label{fig:mass_and_susceptibility_panel}
\end{figure*}

\begin{figure}
    \centering
    \includegraphics[width=\linewidth]{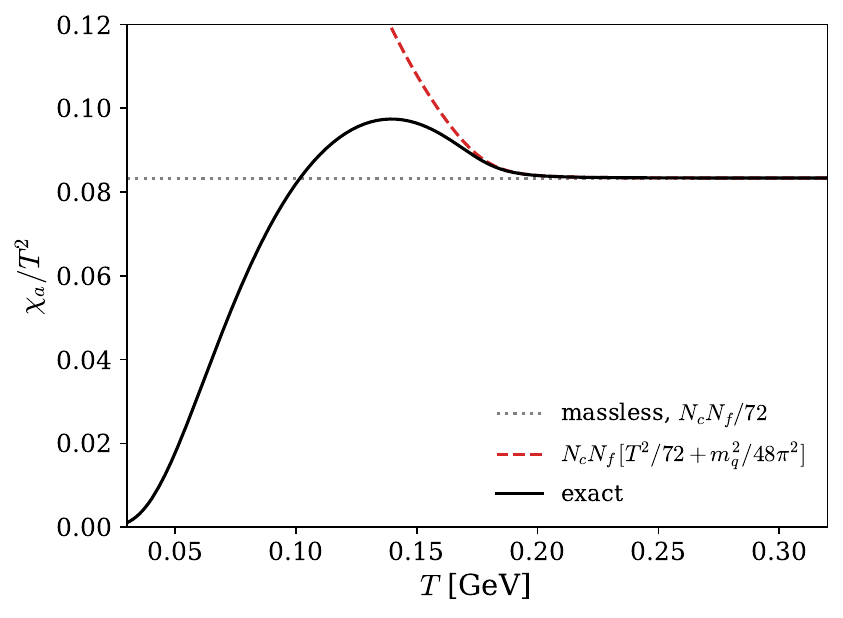}
    \caption{Acceleration susceptibility \eqref{eq:acceleration_susceptibility}, normalized by $T^2$, evaluated at the inertial equilibrium mass $m_q(T,0)$ (the solid curve). The dashed curve is the small-$m_q/T$ approximation \eqref{eq:acceleration_susceptibility_small}, and the dotted line marks the massless value, $\chi_a/T^2 = N_c N_f/72=1/12$. The response is suppressed at low temperature, reaches a maximum $\chi_a/T^2 \simeq 0.09743$ at $T\simeq139.46\,\mathrm{MeV}$, and approaches the massless value from above at high temperature. This peak lies below the thermal-susceptibility crossover temperature $T_{\rm pc}(0)\simeq173.23\,\mathrm{MeV}$.}
    \label{fig:acceleration_susceptibility}
\end{figure}

We discuss the thermodynamic and chiral properties of the QMM in the accelerated ensemble defined above. Comparisons at different $a$ are made at the same local temperature on the reference worldline. The physical accelerated branch is restricted to $T\geq T_{\mathrm U}=a/(2\pi)$. Figures~\ref{fig:thermodynamics_panel} and~\ref{fig:mass_and_susceptibility_panel} also display faded continuations below $T_{\mathrm U}$; these are not assigned an equilibrium interpretation here. Figure~\ref{fig:acceleration_susceptibility}, by contrast, evaluates an acceleration derivative at $a=0$ and has no nonzero Unruh threshold. The numerical evaluation retains the full massive spectral kernel rather than inferring the massive curves from an effective-temperature substitution.

\begin{figure}
    \centering
    \includegraphics[width=\linewidth]{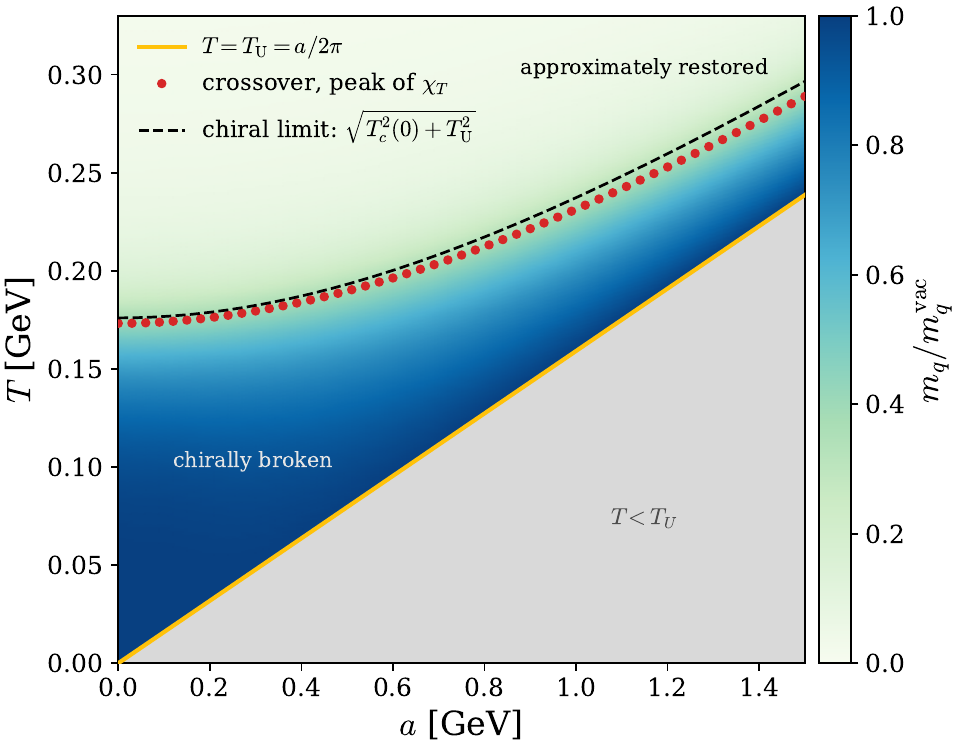}
    \caption{Phase diagram in the $(a,T)$ plane with the full massive one-loop Rindler quark contribution. The color map shows the physical equilibrium mass ratio $m_q/m_q^{\rm vac}$. The red dots mark the maxima of the thermal chiral susceptibility $\chi_T=-(\partial\bar\sigma_0/\partial T)_a$ that correspond to a crossover transition. The physical crossover starts at $T_{\rm pc}(0)\simeq173\,\mathrm{MeV}$ and is described by the phenomenological dependence~\eqref{eq:T_pc_kappa} with the best-fit coefficient $\kappa \simeq 0.93$. The dashed line corresponds to Eq.~\eqref{eq:model_critical_temperature} with $T_c(0)\simeq176\,\mathrm{MeV}$.
    Its form follows from the linear-in-$m_q$ condensate term and the curvature condition. The solid line shows $T_{\mathrm U} = a/(2\pi)$ with $m_q = m_q^{\rm vac}$.}
    \label{fig:placeholder}
\end{figure}

Figure~\ref{fig:thermodynamics_panel} displays the mechanical pressure, the entropy defined at fixed $a$, the stress-tensor energy density, the ratio $s/C_V$, the specific heat, and the trace anomaly. Their acceleration dependence combines the change in the equilibrium quark mass with explicit acceleration terms in the spectral integrals. A larger constituent mass therefore does not imply a universal reduction of pressure, entropy, or energy at fixed temperature. For example, at $T=150\,\mathrm{MeV}$, increasing $a$ from zero to $0.5\,\mathrm{GeV}$ changes $\Delta p/T^4$ from approximately $1.3932$ to $2.0507$ and $\Delta\varepsilon/T^4$ from $6.1317$ to $7.6401$. The accelerated specific-heat curves also contain a substantial background near the Unruh line, so their shapes cannot be described uniformly as a sharper crossover peak. The physical crossover remains smooth. In the fixed-$a$ limit $T\to\infty$, the normalized curves approach the massless-quark limits: $\Delta p/T^4\to7\pi^2N_cN_f/180$, $\Delta\varepsilon/T^4\to7\pi^2N_cN_f/60$, $s/T^3\to7\pi^2N_cN_f/45$, and $s/C_V\to1/3$.

The lower-right panel of Fig.~\ref{fig:thermodynamics_panel} shows $\Delta I/T^4=(\Delta\varepsilon-3\Delta p)/T^4$, where both stress-tensor quantities are normalized to the Minkowski vacuum. This is the trace anomaly at each acceleration, not the difference between an accelerated curve and the inertial curve. For the displayed parameter sets its peak height decreases with acceleration. Its extremum need not coincide with the maximum of the thermal chiral susceptibility, since the two observables involve different combinations of the mass, vacuum contribution, and thermal response. The normalized trace anomaly decreases at high temperature as the fixed-$a$ system approaches the approximately conformal regime.

The faded curves at each graph of Fig.~\ref{fig:thermodynamics_panel} represent the analytical continuations of the results to temperatures below the Unruh temperature, $T < T_{\mathrm U}$. These continuations demonstrate that this region exhibits several unphysical features: the energy density $\Delta\varepsilon$, the mechanical pressure $\Delta p$ and the entropy $s$ become negative, while the speed of sound $c_s$ becomes purely imaginary at $T < T_{\mathrm U}$. This behavior may either signal that the low temperatures $T < T_{\mathrm U}$ are not accessible in nature, or it may also point to the existence of a new phase~\cite{Prokhorov:2023dfg}.

The left panel of Fig.~\ref{fig:mass_and_susceptibility_panel} shows the constituent quark mass $m_q(T,a)=g\bar\sigma_0(T,a)$. The mass is approximately constant at low temperature in the inertial case and decreases smoothly through the physical crossover, retaining a nonzero high-temperature tail because $h\neq0$. Acceleration shifts this decrease to a higher temperature and increases the mass at a fixed temperature within the common physical domain. At the Unruh line, the medium contribution vanishes and the mass equals its vacuum value exactly, $m_q(T_{\mathrm U},a)=m_q^{\rm vac}=300\,\mathrm{MeV}$. Values above the vacuum mass occur only on the faded analytical continuation below $T_{\mathrm U}$. The delayed melting of the condensate is the chiral manifestation of acceleration-induced refrigeration.

The right panel of Fig.~\ref{fig:mass_and_susceptibility_panel} shows the thermal chiral susceptibility $\chi_T$ defined in Eq.~\eqref{eq:thermal_chiral_susceptibility}. Its finite maximum defines the physical pseudocritical temperature. For $a=0$, $0.5$, $0.75$, and $1\,\mathrm{GeV}$, the independent numerical values are $T_{\rm pc}\simeq173.23$, $189.75$, $208.03$, and $231.39\,\mathrm{MeV}$, respectively. The corresponding peak heights are approximately $1.3421$, $1.1855$, $1.1591$, and $1.1938$. Thus, all displayed accelerated peaks are lower than the inertial peak, and their height is not monotonic among the nonzero accelerations. The systematic trend supported by the figure is the displacement of the point of steepest condensate decrease to higher temperature; the figure does not support a monotonic sharpening inferred from an increasing peak height.

Figure~\ref{fig:placeholder} shows the phase diagram and the equilibrium mass normalized to its vacuum value. The red crossover markers rise monotonically with $a$, and the dashed chiral critical line lies above them for the two separately fitted parameter sets used here. The chiral line follows Eq.~\eqref{eq:model_critical_temperature}, with $T_c(0)\simeq176.00\,\mathrm{MeV}$. Its zero-acceleration value follows from the curvature condition $T_c^2(0)=6m_{\rm chiral}^2/(N_cN_fg^2)$. The physical line starts at $T_{\rm pc}(0)\simeq173.23\,\mathrm{MeV}$. Their close intercepts reflect both the chosen vacuum parametrizations and the thermal-susceptibility definition; they are not a universal equality of critical and pseudocritical temperatures.

For the physical crossover, we use the phenomenological fit
\begin{align}
	T_{\rm pc}(a) = \sqrt{T_{\rm pc}^2(0) + \kappa T_{\mathrm U}^2}\,,
    \label{eq:T_pc_kappa}
\end{align}
where the best fit for the phenomenological parameter, $\kappa \simeq 0.9338$, shows the small but noticeable deviation from the original prediction~\eqref{eq:model_critical_temperature} for our data over the sampled interval $0\leq a \leq 1.5\,\mathrm{GeV}$, with the largest temperature residual of about $0.40\,\mathrm{MeV}$. The fit describes the computed crossover line but is not an exact identity for a massive theory. In contrast, the chiral critical line follows directly from the linear-in-$m_q$ condensate term and the vanishing curvature. To separate the refit from explicit symmetry breaking, setting only $h\to0$ while keeping the physical $m^2$, $\lambda$, and $g$ fixed gives a curvature-zero temperature of $168.37\,\mathrm{MeV}$ at $a=0$. This differs from the value $176.00\,\mathrm{MeV}$ obtained after imposing the chiral vacuum inputs anew.

Figure~\ref{fig:acceleration_susceptibility} shows a single response coefficient evaluated at $a=0$. It is not a set of finite-$a$ curves. The full massive result rises from a suppressed low-temperature value to a maximum $\chi_a/T^2\simeq0.09743$ at $T\simeq139.46\,\mathrm{MeV}$, then approaches $N_cN_f/72=1/12$ from above. Since $\Delta p=-V_{\rm eff}+V_0(f_\pi)$ and the effective potential is stationary in the mean field, the implicit variation of the equilibrium mass does not contribute to this first derivative with respect to $a^2$. Both the mass-independent pressure and its finite-mass correction must be differentiated. The small-mass expansion therefore starts as
\begin{equation}
\chi_a(T)=N_cN_f\left[\frac{T^2}{72}+\frac{m_q^2(T,0)}{48\pi^2}+\cdots\right],
\label{eq:acceleration_susceptibility_small}
\end{equation}
which is valid for $m_q(T,0)\ll T$ and cannot describe the low-temperature region by itself. The exact dependence on $m_q/T$ of this second-order acceleration coefficient can be written as the convergent massive series given below. With $x=m_q(T,0)/T$,
\begin{equation}
\frac{\chi_a}{T^2}=\frac{N_cN_f}{12\pi^2}\sum_{n=1}^{\infty}(-1)^{n+1}\left[x^2K_2(nx)+nx^3K_1(nx)\right].
\label{eq:chi_a_massive_audit}
\end{equation}
This expression is exact in $m_q/T$ for the coefficient at $a=0$, not an expression of all-orders at finite acceleration. It is obtained from the second-order free-Dirac stress-tensor coefficient, converting thermal acceleration to the positive proper-acceleration magnitude used here. The relevant derivations are given 
in Ref.~\cite{Palermo:2021hlf} and in Appendix~B of Ref.~\cite{Becattini:2025oyi}. The nonzero massless term explains the finite high-temperature limit. The maximum of this acceleration response and the maximum of $\chi_T$ characterize different observables and therefore should not be identified.

\section{Conclusions}
\label{sec:conclusions}

We have investigated the thermodynamic consequences of uniform acceleration in the two-flavor Quark--Meson Model at finite temperature. The mesonic fields were treated at the mean-field level, and the fermionic contribution was included at one loop within the co-accelerating prescription specified in this work. Our calculations used a boost-equilibrium ensemble and Minkowski-vacuum subtraction. The chiral limit provided a benchmark against the acceleration-as-refrigeration mechanism previously obtained in
scalar and NJL theories \cite{Chernodub:2025ovo}, while the physical limit allows us to test whether the same behavior survives when explicit chiral symmetry breaking keeps the constituent mass finite and replaces the phase transition by a crossover. 

Our calculations show that acceleration enhances the chiral symmetry breaking, leading to an increase of the critical temperature in accelerated plasma. The acceleration thus acts as a refrigeration of the strongly-interacting medium. The effect is strongest in the chiral limit. Although this increase is largest in the chiral limit, it diminishes with increasing quark mass, and persists at the physical quark mass. For the acceleration strength $a=0.5\,\mathrm{GeV}$, the pseudocritical temperature increases from approximately $T_{\rm pc} \simeq 173.23\,\mathrm{MeV}$ to $T_{\rm pc} \simeq 189.75\,\mathrm{MeV}$.

The thermodynamic results contain explicit acceleration contributions, in addition to the effect of the changing constituent mass. Although qualitatively confirming the refrigeration effect, our results do not support universal suppression of pressure, entropy, and energy at fixed temperature or universal shift and sharpening of every extrema. The stress-tensor pressure $\Delta p$ must be distinguished from the Gibbs pressure $p_G$ associated with the entropy at fixed acceleration $a$. Consequently, identifying a propagating sound mode requires further analysis. At fixed acceleration $a$ and asymptotically high temperature $T$, the normalized quantities approach their massless-quark limits. The acceleration susceptibility evaluated at $a=0$ has a finite-mass maximum below $T_{\rm pc}(0)$ and tends to its value at the chiral limit, $\chi_a/T^2=N_cN_f/72$, rather than zero.

At temperatures $T$ below the Unruh temperature, $T < T_{\mathrm U}$, the Minkowski-subtracted thermodynamic quantities exhibit an anomalous behaviour: pressure, energy density, and entropy become negative, while the speed of sound appears to be purely imaginary, signaling an instability of the ground state~\cite{Prokhorov:2023dfg}. Whether this anomalous behavior signals the existence of a new phase requires additional investigation.

Several other avenues also open up naturally with this study. Mesonic contributions beyond the tree level can be included, e.g. with the functional renormalization group for testing the robustness of the refrigeration effect. Coupling the quarks with a Polyakov-loop background would give access to the deconfinement sector and allow direct comparisons with lattice QCD studies~\cite{Chernodub:2024wis, Braguta:2026mjr}. The present framework can also be extended to systems with finite baryon chemical potential and combined with rotation, both of which are relevant for heavy-ion collisions.

\section*{Acknowledgments}
This work was supported by the  Conselho Nacional de Desenvolvimento Cient\'ifico e Tecno\-l\'o\-gico  (CNPq) grants 312032/2023-4, 402963/2024-5, 45182/2024-5 and 404964/2025-7 (R.L.S.F.), and Funda\c{c}\~ao de Amparo \`a Pesquisa do Estado do Rio Grande do Sul (FAPERGS) grants 24/2551-0001285-0 and 23/2551-0001591-9 (R.L.S.F.). The work is also part of the project Instituto Nacional de Ci\^encia e Tecnologia - F\'isica Nuclear e Aplica\c{c}\~oes (INCT - FNA) grants 464898/2014-5 and 408419/2024-5 (R.L.S.F.), and supported by the Ser\-ra\-pi\-lhei\-ra Institute grant Serra - 2211-42230 (R.L.S.F.). R.L.S.F. acknowledges the kind hospitality of the Center for Nuclear Research at Kent State University, where part of this work was done. M.K. and A.B. acknowledge EU’s NextGenerationEU instrument through the National Recovery and Resilience Plan of Romania- Pillar III C9-I8, managed by the Ministry of Research, Innovation and Digitization, within the project entitled “Facets of Rotating Quark-Gluon Plasma” (FORQ), contract no. 760079/23.05.2023 code CF 103/15.11.2022.

\appendix

\section{Massless Unruh potential}
\label{app:V0}

In this appendix we derive $V^{0}_{\rm Unruh}$ (i.e. Eq.~\eqref{eq:V0_Unruh}) from the modes~\eqref{eq:modes_u_v} at $m_q=0$ ($\omega_\perp=p_\perp$),
per Dirac field. At $\xi=1/a$ a mode proportional to $e^{-i\nu\eta}$ carries the local energy density
$E\,\psi^\dagger\psi$, with $E=a\nu$. With the projectors $\Pi_\pm=(1\pm A)/2$, $A=\gamma^0\gamma^1$,
the matrix-valued Bessel function decomposes as $K_{i\nu-A/2}=\Pi_+K_{i\nu-1/2}+\Pi_-K_{i\nu+1/2}$.
Using ${\rm Tr}_4[\Pi_\pm P]=1$ for the projector~\eqref{eq:projector_K_modes} and
$|K_{i\nu-1/2}(z)|=|K_{i\nu+1/2}(z)|\equiv|K_+(z)|$ for real $z$, where $K_+=K_{1/2+i\nu}$, one finds
\begin{equation}
\sum_s u^\dagger u=\sum_s v^\dagger v=\frac{p_\perp\cosh(\pi\nu)}{\pi^4}\,|K_+(p_\perp\xi)|^2 .
\end{equation}
Integrating over ${\boldsymbol p}_\perp$ with $p_\perp=as$ and using~\cite{Gradshteyn}
\begin{equation}
\int_0^\infty{\mathrm d}s\,s^2\bigl|K_{\frac12+i\nu}(s)\bigr|^2
=\tfrac12\bigl|\Gamma(\tfrac32+i\nu)\bigr|^2=\frac{\pi}{2}\,\frac{\nu^2+\frac14}{\cosh(\pi\nu)}\,,
\end{equation}
the factor $\cosh(\pi\nu)$ cancels, and the density of states seen by the observer becomes
\begin{equation}
D(E)=\frac{1}{\pi^2}\Bigl(E^2+\frac{a^2}{4}\Bigr).
\label{eq:app_dos}
\end{equation}
Counting particles and antiparticles and subtracting the Minkowski vacuum ($a/T=2\pi$), the energy density is
\begin{align}
\varepsilon_0&=\frac{2}{\pi^2}\int_0^\infty{\mathrm d}E\,E\Bigl(E^2+\frac{a^2}{4}\Bigr)
\Bigl[n_F\Bigl(\frac{E}{T}\Bigr)-n_F\Bigl(\frac{E}{T_{\mathrm U}}\Bigr)\Bigr]\nonumber\\
&=\frac{7\pi^2}{60}\bigl(T^4-T_{\mathrm U}^4\bigr)+\frac{a^2}{24}\bigl(T^2-T_{\mathrm U}^2\bigr)\nonumber\\
&=\frac{\pi^2}{60}\bigl(T^2-T_{\mathrm U}^2\bigr)\bigl(7T^2+17T_{\mathrm U}^2\bigr),
\end{align}
with $n_F(x)=1/(e^x+1)$ (note that $n_F(E/T)$ and $n_F(E/T_{\mathrm U})$ are the same as $n_\alpha(\nu)$ and $n_{2\pi}(\nu)$ listed in Eq.~\eqref{eq:list_of_relations}, respectively). For the conformal massless field, the Minkowski-normalized stress tensor is traceless and, by the symmetries of the boost-thermal state, isotropic, $\langle T^\mu{}_\nu\rangle\propto{\rm diag}(3,-1,-1,-1)$. Hence $p_0=\varepsilon_0/3$ and we get back Eq.~\eqref{eq:V0_Unruh}, which vanishes at $T=T_{\mathrm U}$ and reduces to the Stefan--Boltzmann result at $a=0$.

\bibliography{ref_acc}


\end{document}